\documentclass[sigconf,nonacm,pbalance]{acmart}
\usepackage{tabularx}
\setcopyright{none}
\authorsaddresses{}
\hypersetup{hidelinks,bookmarksnumbered=true}
\newcolumntype{L}[1]{>{\raggedright\arraybackslash}p{#1}}
\newcolumntype{Y}{>{\raggedright\arraybackslash}X}
\begin{document}
\raggedbottom

\title{A Survey of AI Agents in Financial Fraud Detection}

\author{Nan Jiang}
\authornote{These authors contributed equally. The order is random.}
\affiliation{%
  \institution{University of Miami}
  \city{Coral Gables}
  \state{Florida}
  \country{USA}}
\email{nxj286@miami.edu}

\author{Yunbai Zhang}
\ifcsname if@ACM@corresponding@present\endcsname
  \correspondingauthor
  \authornotemark[2]
\else
  \authornotemark[1]
  \authornote{Corresponding author.}
\fi
\affiliation{%
  \institution{The Vanguard Group}
  \city{Malvern}
  \state{Pennsylvania}
  \country{USA}}
\begingroup
\catcode`\_=12
\email{yunbai_zhang@vanguard.com}
\endgroup

\author{Yuhan Ren}
\affiliation{%
  \institution{University of Pennsylvania}
  \city{Philadelphia}
  \state{Pennsylvania}
  \country{USA}}
\email{leonren@alumni.upenn.edu}

\author{Heze Ma}
\affiliation{%
  \institution{Columbia University}
  \city{New York}
  \state{New York}
  \country{USA}}
\email{hm2938@columbia.edu}

\renewcommand{\shortauthors}{Jiang, Zhang, Ren, and Ma}

\begin{abstract}
Financial fraud detection requires institutions to assess risk, investigate suspicious activity, and adapt detection strategies as fraud patterns evolve. This survey examines how reinforcement learning agents and large language model (LLM) agents support these decisions. We propose a taxonomy that organizes 16 tasks across five domains, including transaction fraud, application and identity fraud, payment scams, merchant and seller fraud, and illicit fund flows. We identify two recurring mechanisms through which agents improve fraud detection and investigation. Within individual cases, agents use intermediate evidence to guide subsequent inquiries and interventions. Across cases, they use historical feedback to refine detection rules and optimize predictive models. We compare representative approaches against their respective baselines and examine commonly used benchmarks, labeling strategies, and evaluation metrics. Our analysis identifies reported improvements in detection accuracy, intervention timing, and investigative efficiency. However, evidence of their impact on actual financial losses remains limited. We discuss open research challenges in evaluating agent performance under realistic operational constraints.
\end{abstract}

\maketitle

\setlength{\dbltextfloatsep}{9.5pt plus 2pt minus 2pt}
\setcounter{dbltopnumber}{1}

\section{Introduction}\label{sec:introduction}

Financial fraud poses a significant challenge to financial institutions, payment service providers, and consumers. In 2025, reported fraud losses borne by credit transfer users in the European Economic Area (EEA) increased by 39\% compared with the previous year~\cite{ref97}. A substantial share of payment fraud involves the manipulation of legitimate customers. In 2024, such fraud accounted for 74\% of the total value of fraudulent credit transfers in the EEA~\cite{ref87}. These cases illustrate a fundamental limitation of conventional payment security measures. Financial institutions can successfully authenticate customers while remaining unable to determine whether they have been deceived into authorizing a transaction.

Financial fraud detection encompasses transaction screening, identity verification, scam prevention, merchant assessment, and the investigation of suspicious fund flows. Each task requires financial institutions to balance fraud losses against false positives, operational costs, and customer inconvenience. Machine learning and deep learning models estimate fraud risk using transaction histories, behavioral patterns, and relationships among financial entities~\cite{ref2,ref3,ref4}. However, risk predictions alone provide limited guidance on what additional evidence to collect, when to intervene, or how to adapt detection strategies to emerging fraud patterns.

Artificial intelligence (AI) agents extend these capabilities through sequential decision-making, planning, memory, tool use, and feedback. Reinforcement learning (RL) agents learn policies that account for the consequences of successive actions, while large language model (LLM) agents can interpret heterogeneous information, retrieve additional evidence, and revise their decisions as new information becomes available. For example, Qu et~al.~\cite{ref6} develop an RL agent that determines when to intervene across multiple stages of payment authorization. SR-Fraud~\cite{ref10} uses an LLM agent to analyze previously undetected fraudulent transactions and propose new detection rules, which are subsequently evaluated against historical outcomes.

Despite growing research interest, existing studies vary considerably in their objectives, agent architectures, data sources, and evaluation protocols. Improvements in transaction classification, evidence retrieval, or investigative efficiency represent distinct outcomes, each requiring different forms of validation. These differences motivate a systematic examination of how AI agents support financial fraud detection, which limitations they address, and how their effectiveness can be evaluated across financial domains.

\subsection{Related Work}\label{sec:related}

Existing surveys examine financial fraud detection and AI agents from several perspectives. Thivaios et~al.~\cite{ref88} review machine learning and deep learning approaches to financial fraud detection, covering model architectures, data modalities, and deployment challenges. Dong et~al.~\cite{ref89} investigate LLM agents across financial applications, including fraud detection, within a broader discussion of agent architectures and real-world deployment. Gabani~\cite{ref90} examines the operational evidence supporting LLM-based fraud detection and investigation, with particular attention to latency, computational cost, and human review. Fu~\cite{ref91} surveys foundation models and investigative agents for financial fraud and financial crime, organizing existing research according to the financial risk-control lifecycle and the strength of supporting evidence.

These studies provide a foundation for understanding predictive models, agent architectures, and operational challenges. However, the relationship between specific financial decisions, agent capabilities, and evaluation criteria remains less systematically examined across fraud domains.

For example, memory serves different purposes in payment scam detection and illicit fund flow investigation. ORACLE~\cite{ref41} retrieves historical interactions across applications to identify emerging scam patterns. In cryptocurrency transaction networks, Buu and Kim~\cite{ref75} use recurrent memory to track previously visited address clusters and guide subsequent graph traversal. The effectiveness of memory in the former application depends on detection accuracy and warning timeliness, whereas its effectiveness in the latter depends on the ability to identify informative transaction paths and improve suspicious subgraph classification.

This survey complements existing work by organizing AI agents according to the financial decisions they support. This perspective enables a structured comparison of the underlying detection challenges, agent mechanisms, and empirical outcomes across financial fraud applications.

\subsection{Taxonomy Overview}\label{sec:taxonomy-overview}

We propose a taxonomy of AI agents in financial fraud detection and investigation comprising five domains and sixteen subdomains. The taxonomy classifies existing studies according to the primary financial decision under investigation, the evidence available to the agent, and the actions required to address the corresponding fraud risk.

\begin{itemize}
  \item \textbf{Transaction Fraud} focuses on identifying fraudulent transactions, determining appropriate screening actions, investigating flagged transactions, and improving detection rules and predictive models.
  \item \textbf{Application and Identity Fraud} focuses on verifying applicant identities and assessing the authenticity of submitted information, biometric evidence, and financial documents.
  \item \textbf{Payment Scams} focuses on identifying deceptive interactions, assessing the circumstances surrounding authorized payments, and supporting timely customer intervention and incident reporting.
  \item \textbf{Merchant and Seller Fraud} focuses on verifying business affiliations, identifying deceptive storefronts, and assessing fraudulent behavior among marketplace sellers.
  \item \textbf{Illicit Fund Flows} focuses on identifying suspicious transaction networks, tracing funds across multiple accounts, and verifying the evidence supporting investigative conclusions.
\end{itemize}

A single fraud incident may involve multiple domains. For example, a fraudulent online purchase may require a payment provider to assess transaction risk, determine whether the customer was deceived, investigate the legitimacy of the seller, and trace the subsequent movement of funds. Each decision involves different evidence, available actions, and evaluation criteria.

\begin{figure*}[!t]
  \centering
  \includegraphics[width=.76\linewidth]{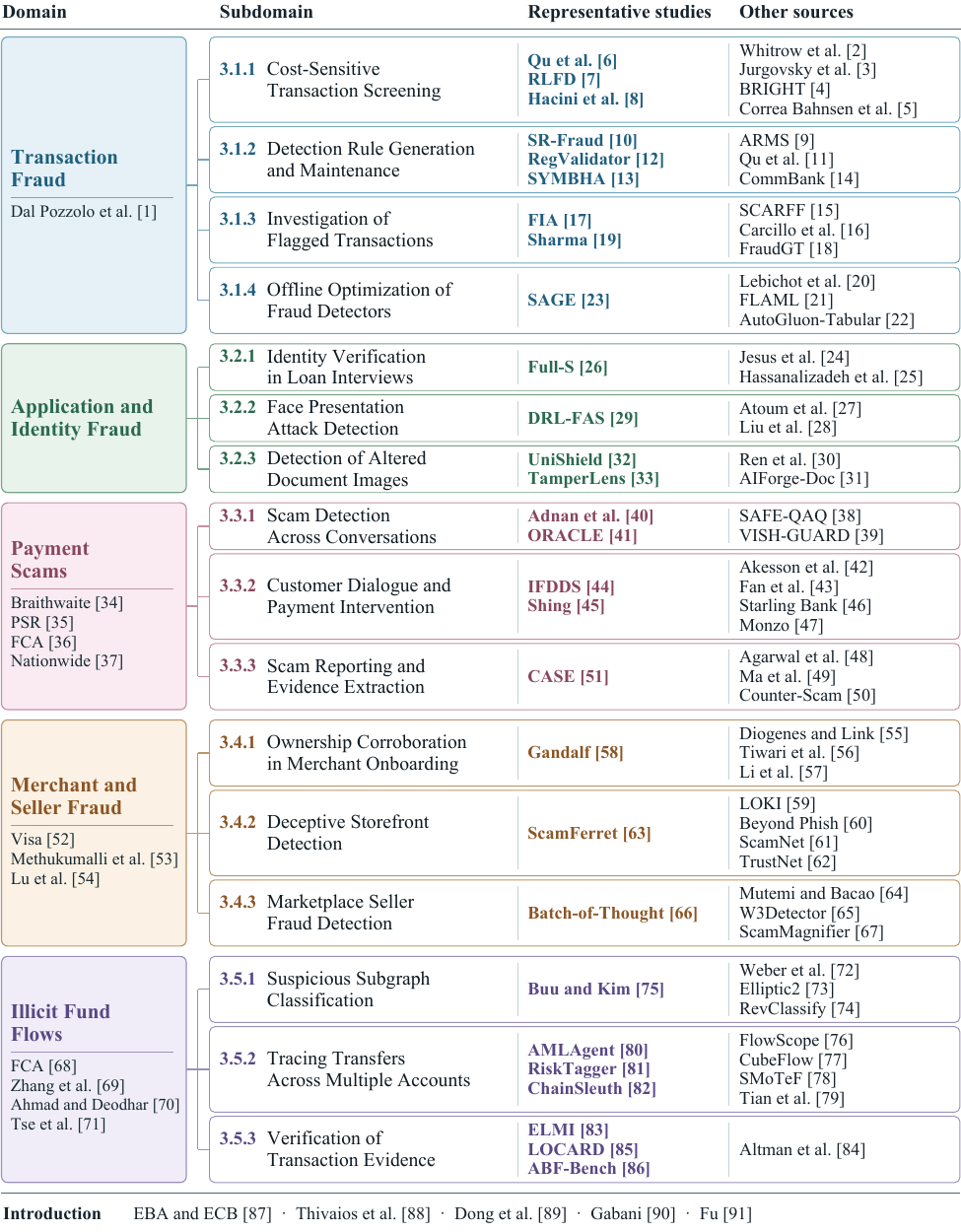}
  \caption{Five domains and sixteen subdomains of financial fraud detection and investigation. Sources under each domain provide business context. The final row lists selected background studies introduced in Section~\ref{sec:introduction}.}\label{fig:taxonomy}
  \Description{A tree groups sixteen decisions into transaction fraud, application and identity fraud, payment scams, merchant and seller fraud, and illicit fund flows. Each branch links a task to the studies and other sources discussed in Section 3.}
\end{figure*}

Across these domains, we identify two recurring patterns of agent behavior. Within individual cases, agents use intermediate observations to guide subsequent inquiries, evidence collection, and interventions. Across cases, agents use feedback from previous decisions to refine detection rules, revise model configurations, and improve future detection strategies. Figure~\ref{fig:taxonomy} presents the complete taxonomy and representative studies associated with each subdomain.

\subsection{Contribution}\label{sec:contribution}

This survey makes three primary contributions.

\begin{itemize}
  \item \textbf{A decision-based taxonomy of AI agents in financial fraud detection.} We organize sixteen subdomains into five financial fraud domains according to the decisions agents support. The taxonomy provides a consistent framework for classifying existing research and distinguishing related tasks across financial applications.
  \item \textbf{A comparative analysis of agent mechanisms and capabilities.} We examine the limitations of conventional approaches and analyze how RL and LLM agents address these limitations through sequential decision-making, planning, memory, tool use, and reflection. We compare representative methods with their respective baselines and identify recurring patterns of agent behavior across domains.
  \item \textbf{A systematic assessment of evaluation methods and benchmarks.} We examine commonly used datasets, labeling strategies, evaluation metrics, and experimental protocols. We distinguish improvements in predictive performance, evidence retrieval, customer intervention, and investigative efficiency, and identify limitations in assessing the financial impact of agent-based approaches.
\end{itemize}

The remainder of this survey is organized as follows. Section~\ref{sec:overview} illustrates how different financial decisions arise within a single fraud incident. Section~\ref{sec:detail} examines the five domains and their corresponding subdomains in detail. Section~\ref{sec:evaluation} discusses evaluation methods, label acquisition, and comparative assessment. Section~\ref{sec:benchmarks} reviews commonly used benchmarks and datasets. Section~\ref{sec:outlook} identifies open research challenges and outlines directions for future work.

\section{Applying the Taxonomy to Financial Fraud Detection}\label{sec:overview}

A financial fraud incident often involves multiple decisions at different stages of a financial transaction. As an investigation progresses, the availability of new information may change both the assessment of fraud risk and the actions required to mitigate it. Understanding how these decisions are related provides a basis for examining the role of AI agents across financial fraud applications.

Consider the online purchase introduced in Section~\ref{sec:taxonomy-overview}. A seller promises a rebate if the buyer completes a purchase through a bank transfer. After receiving the payment, the seller transfers the funds to another account and requests an additional payment to release the rebate. The buyer’s bank can observe the transaction amount, recipient, and payment history. However, determining whether the second payment is associated with a scam requires additional information about the seller’s original offer, the purpose of the payment, and the relationship between the parties involved.

\begin{samepage}
This example illustrates how a single fraud incident can generate several related but distinct tasks. Each task involves a specific financial decision, a set of available observations, and a corresponding outcome. We classify studies according to the primary decision under evaluation. Studies of conventional detection methods, benchmarks, and industry practices provide the context and baselines for evaluating agent-based approaches.\par
\end{samepage}

\begin{table*}[t]
  \centering
  \caption{Decisions, outputs, and representative studies across the five domains.}\label{tab:domains}
  \small
  \setlength{\tabcolsep}{3.5pt}
  \begin{tabularx}{\linewidth}{@{}L{.155\linewidth}L{.265\linewidth}L{.215\linewidth}Y@{}}
    \toprule
    \textbf{Domain} &
    \textbf{Decision} &
    \textbf{Main output} &
    \textbf{Representative studies} \\
    \midrule
    Transaction Fraud &
    Determine how to handle a payment or revise a detector. &
    Payment decision, rule, or trained model &
    Qu et~al.~\cite{ref6}, SR-Fraud~\cite{ref10}, FIA~\cite{ref17}, SAGE~\cite{ref23} \\
    \addlinespace[3pt]
    Application and Identity Fraud &
    Select checks on a claim, live image, or document. &
    Claim verdict, spoof score, or altered region &
    Full-S~\cite{ref26}, DRL-FAS~\cite{ref29}, UniShield~\cite{ref32}, TamperLens~\cite{ref33} \\
    \addlinespace[3pt]
    Payment Scams &
    Assess deception and decide when to intervene. &
    Risk estimate, warning, or structured report &
    ORACLE~\cite{ref41}, IFDDS~\cite{ref44}, Shing~\cite{ref45}, CASE~\cite{ref51} \\
    \addlinespace[3pt]
    Merchant and Seller Fraud &
    Check a business affiliation, storefront, or seller profile. &
    Referral decision or seller assessment &
    Gandalf~\cite{ref58}, ScamFerret~\cite{ref63}, Batch-of-Thought~\cite{ref66} \\
    \addlinespace[3pt]
    Illicit Fund Flows &
    Identify linked transfers and test the inferred pattern. &
    Subgraph label, transfer path, or verified claim &
    Buu and Kim~\cite{ref75}, AMLAgent~\cite{ref80}, RiskTagger~\cite{ref81}, ELMI~\cite{ref83} \\
    \bottomrule
  \end{tabularx}
\end{table*}

Figure~\ref{fig:taxonomy} presents the hierarchical structure of the proposed taxonomy, mapping the five financial fraud domains to sixteen subdomains and their representative studies.

\subsection{Financial Decisions Across Fraud Domains}\label{sec:2-1}

The initial decision concerns whether a payment should proceed. During transaction screening, financial institutions assess the available risk indicators and determine whether to approve, decline, or refer a payment for further review. An RL agent can incorporate the authorization stage and updated risk scores into its decision-making process~\cite{ref6}. When subsequent investigations reveal previously undetected fraud, the resulting feedback can also inform the development and revision of detection rules~\cite{ref10}.

The investigation may extend to the identity of the individuals associated with the transaction. For example, an account receiving fraudulent payments may have been opened using stolen credentials or altered documents. In such cases, verifying the authenticity of the original application becomes relevant. Interview agents use previous responses to select questions that provide additional evidence about an applicant’s identity~\cite{ref26}. Visual agents similarly direct attention toward informative facial regions or potentially altered document fields~\cite{ref29,ref33}.

In the purchase example, establishing the authenticity of the buyer’s identity provides limited information about the circumstances under which the payment was authorized. Identifying the scam requires reconstructing the interaction between the buyer and the seller. Agents can retrieve relevant information from previous conversations~\cite{ref41} or obtain additional evidence through adaptive questioning~\cite{ref44}. The information collected can subsequently support personalized warnings~\cite{ref45} or the preparation of structured incident reports~\cite{ref51}.

The investigation may also require an independent assessment of the seller. Information disclosed on a storefront, including its terms of sale and registered business name, can provide additional sources of evidence. ScamFerret~\cite{ref63} uses this information to investigate the legitimacy of online retailers through external searches. During merchant onboarding, Gandalf~\cite{ref58} combines information from corporate records and publicly available sources to corroborate business affiliations and determine whether further manual review is necessary.

Once funds have been transferred, investigators may need to determine how the proceeds move across accounts. This process becomes particularly challenging when funds are distributed among multiple recipients or exchanged for different assets. Tracing agents examine intermediate transactions to identify subsequent transfers and prioritize potential recipients~\cite{ref80,ref81}. Independent verification agents can then assess whether the retrieved transaction records support the reported fund flow patterns~\cite{ref83}.

These decisions may occur independently or concurrently. A payment provider may intervene before the legitimacy of the seller has been established, while investigators continue tracing funds from an earlier transaction. Table~\ref{tab:domains} summarizes the principal decisions, outputs, and representative studies associated with each domain.

\begin{figure*}[t]
  \centering
  \includegraphics[width=.81\linewidth]{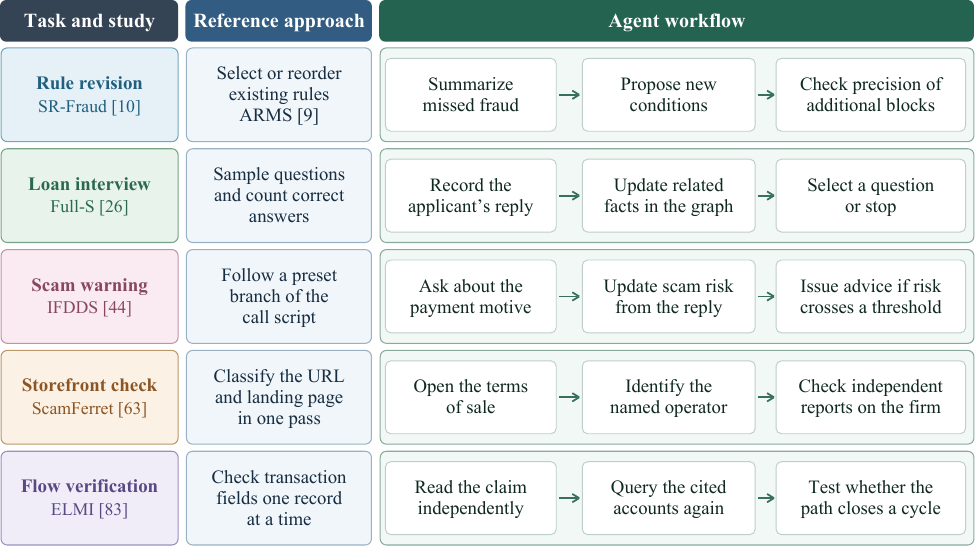}
  \caption{How intermediate evidence changes the next action. The first row contrasts rule selection in ARMS~\cite{ref9} with rule generation in SR-Fraud~\cite{ref10}. Section~\ref{sec:detail} reports the experimental comparisons for each task.}\label{fig:workflows}
  \Description{Five rows compare fixed procedures with the successive observations and decisions used to revise a rule, conduct an interview, warn a customer, check a storefront, or verify a transfer path.}
\end{figure*}

\subsection{Agent Decision-Making and Evidence Acquisition}\label{sec:2-2}

Across the five domains, a common characteristic of AI agents is their ability to adapt subsequent actions based on intermediate observations. In this survey, we consider a system an agent when it uses its current state or accumulated feedback to select actions that influence subsequent observations, decisions, or detection strategies.

The specific mechanisms underlying these decisions vary across applications. RL agents learn policies that associate observed states with actions and their expected rewards~\cite{ref6}. LLM agents use memory to retrieve relevant historical information~\cite{ref41}, planning to identify unresolved questions, and tools to obtain additional evidence~\cite{ref17}. Reflection enables agents to examine previous outcomes and identify potential improvements to detection rules~\cite{ref10} or model training procedures~\cite{ref23}.

The value of these mechanisms depends on how intermediate evidence influences subsequent decisions. In identity verification, for example, a correct response to an interview question may reduce the additional information obtainable from a closely related question. A dialogue agent can use this dependency to select a more informative question or terminate the interview~\cite{ref26}. In storefront verification, identifying a company name in the terms of sale provides an opportunity to retrieve independent information about the business~\cite{ref63}. In the former case, the observation reduces the need for additional inquiry. In the latter, it identifies a new source of evidence.

A similar process applies to the maintenance of fraud detection systems. Conventional rule management approaches, such as ARMS~\cite{ref9}, optimize the selection and ordering of existing detection rules. SR-Fraud~\cite{ref10} extends this process by examining previously missed fraud cases, proposing new rule conditions, and evaluating their incremental precision against historical transaction outcomes. SAGE~\cite{ref23} applies feedback to the optimization of fraud detection models by revising training code and evaluating the resulting changes in predictive performance.

Figure~\ref{fig:workflows} illustrates how intermediate observations guide subsequent actions across representative applications. The comparison highlights the relationship between the limitations of existing approaches, the evidence acquired by an agent, and the decisions enabled by that evidence.

The distinction between agent actions and their outcomes is particularly important when assessing the effectiveness of these systems. In the purchase example, a customer may cancel the second payment after receiving a warning. The cancellation records an observable response to the intervention, while estimating the financial loss prevented requires additional evidence. Similarly, identifying a sequence of related transfers establishes a potential fund flow path, although determining the involvement of individual account holders requires further investigation.

These distinctions provide the basis for the analysis in Section~\ref{sec:detail}. For each subdomain, we examine the underlying financial decision, the limitations of existing approaches, the mechanisms through which agents address these limitations, and the empirical evidence supporting their effectiveness.

\section{Taxonomy in Detail}\label{sec:detail}

For each task, we identify the decision that an existing method leaves open. We examine how the agent represents the available evidence, what action it takes and how the result compares with the baseline.

\subsection{Transaction Fraud}\label{sec:transaction-fraud}

Card issuers and payment processors screen a purchase while authorization is still in progress. Fraud reports and chargebacks arrive later, and only a small share of transactions receive prompt analyst review~\cite{ref1}. A missed fraud produces a loss, a false decline interrupts a legitimate purchase, and each referral occupies limited review capacity. The studies below distinguish decisions made during authorization from investigations and changes to the detector itself.

\subsubsection{Cost-Sensitive Transaction Screening}\label{sec:3-1-1}

Transaction screening requires financial institutions to balance fraud losses against the cost of declining legitimate payments. Supervised models estimate fraud probabilities from transaction histories and account relationships~\cite{ref2,ref3,ref4}. Even when these estimates are well calibrated~\cite{ref5}, a uniform threshold treats payments with the same score alike, regardless of the amount at stake.

A reinforcement learning agent learns from the penalties assigned to missed fraud and false declines. Increasing the penalty for a missed fraud encourages the agent to intervene at a lower level of risk.

RLFD~\cite{ref7} uses an LSTM to summarize recent transfers and trains a deep Q-network with a higher penalty for missed fraud. On Intesa Sanpaolo data, recall exceeded that of gradient-boosted trees at their default threshold, although the trees ranked transfers better overall. To distinguish transactions with similar numerical features, Hacini et~al.~\cite{ref8} added DistilBERT embeddings to the agent’s state. On synthetic PaySim data, this improved precision and recall over structured inputs alone.

Beyond deciding which purchases to block, eBay’s agent~\cite{ref6} learned when to intervene. Its reward accounted for transaction value across screening decisions before and after issuer authorization. A large language model (LLM) refined that reward using feedback from earlier trials. At matched dollar-weighted recall, the agent blocked less legitimate spending than screening on the initial score alone.

The comparison at equal recall matters because a lower threshold alone can catch more fraud by declining more purchases.

\begin{figure*}[t]
\centering
\includegraphics[width=.76\linewidth]{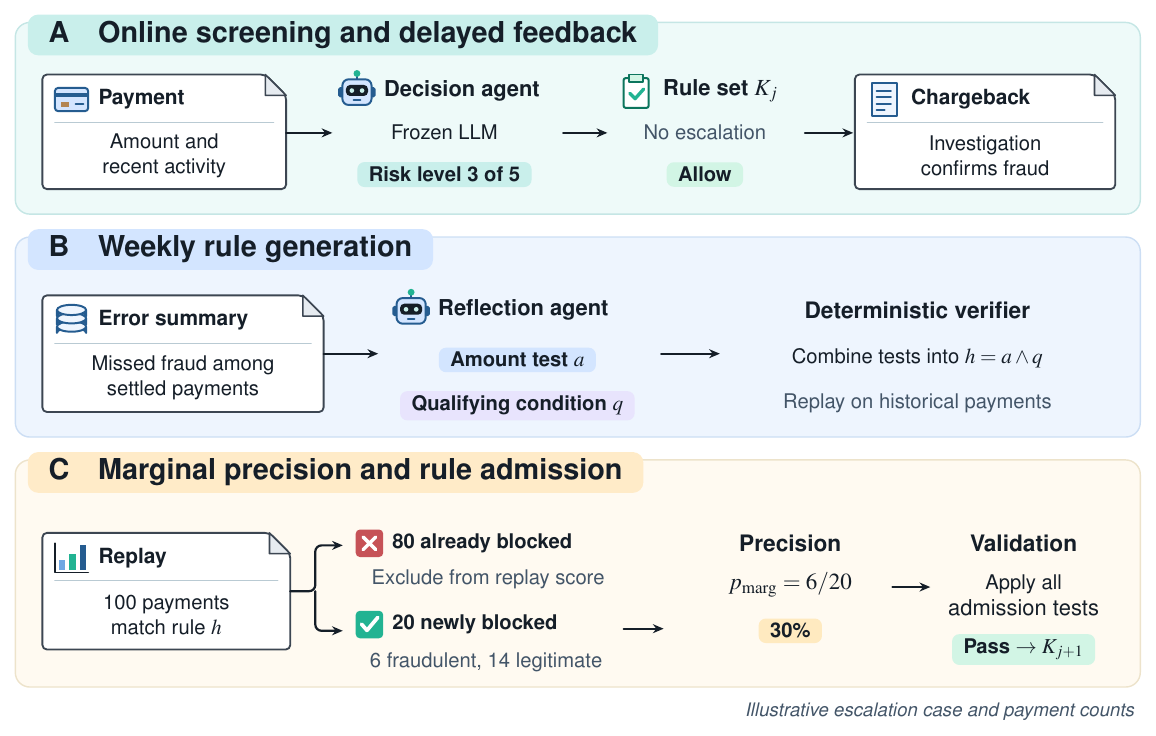}
\caption{\textbf{Payment rule updates in SR-Fraud~\cite{ref10}.} The agent proposes conditions from missed cases. The verifier checks precision on newly blocked payments, sample size and confidence bounds.}
\label{fig:agent-3-1-2}
\Description{A chargeback reveals a missed payment. The verifier excludes 80 previously blocked payments and counts six frauds among 20 additional matches for a marginal precision of 30 percent.}
\end{figure*}

\subsubsection{Detection Rule Generation and Maintenance}\label{sec:3-1-2}

As fraud patterns evolve, financial institutions must update detection rules to capture emerging fraud while limiting false positives. Rule management systems such as ARMS~\cite{ref9} optimize the selection and priority of existing rules. Although traditional rule mining extends this capability to discovering new conditions, the combinatorial growth of candidate rules makes exhaustive search impractical. Greedily adding conditions to improve precision can narrow a rule until it matches very few fraudulent transactions~\cite{ref10}.

A rule generation agent can narrow the search by comparing the frauds that escaped the current rules with the legitimate payments those rules allowed. A feature that separates the two groups suggests a condition to test. The distribution of that feature in each group suggests a range of thresholds.

For example, SR-Fraud’s reflection agent~\cite{ref10} proposes transaction amount thresholds and qualifying conditions from weekly error summaries. A deterministic verifier combines these conditions and evaluates their marginal precision on historical transactions that the existing policy would have allowed (Figure~\ref{fig:agent-3-1-2}). This prevents redundant rules from receiving credit for previously detected fraud. Under the same verification framework, the reflection agent achieved higher F1 and dollar-weighted recall than conventional rule mining algorithms, although the methods blocked different shares of payments.

Model explanations provide another source of guidance. Qu et~al.~\cite{ref11} use SHAP attributions to direct rule generation toward underweighted fraud signals. To refine candidate rules, RegValidator~\cite{ref12} adjusts SQL thresholds through execution feedback, while SYMBHA~\cite{ref13} evaluates fraud coverage and false positives against labeled transactions. Commonwealth Bank~\cite{ref14} further incorporates analyst approval before deployment.

For a bank deciding whether to add a rule, the relevant cases are the payments on which the new and existing rules disagree.

\subsubsection{Investigation of Flagged Transactions}\label{sec:3-1-3}

Investigating a flagged transaction requires distinguishing fraud from unusual but legitimate activity. Detection models estimate the probability of fraud~\cite{ref15}, while active learning strategies prioritize transactions for review~\cite{ref16}. Even an accurate ranking leaves the investigator to decide which evidence to retrieve next. The scores describe the risk or review priority of each transaction, but they do not estimate which follow-up query would best resolve the uncertainty left by earlier findings.

Investigation agents keep a record of the evidence collected so far. A finding that supports more than one explanation gives the agent a reason to make another query. The answer determines which explanation it pursues.

For example, the Fraud Investigation Assistant (FIA)~\cite{ref17} investigates whether a purchase far from home represents an isolated anomaly. Its Orchestrator directs the Coding Agent to retrieve and map the cardholder’s transactions over the preceding week. When the Vision Agent identifies transaction clusters near both the cardholder’s home and the flagged purchase, the Orchestrator incorporates this finding into the investigation state and redirects the analysis toward comparing activity across the two locations. Using the resulting investigation reports to reassess selected FraudGT~\cite{ref18} predictions improved overall F1 on two synthetic datasets.

On PaySim, an agent sometimes reversed a correct decision after giving too much weight to similarities with past cases~\cite{ref19}. Section~\ref{sec:evaluation} examines how the choice of cases for review affects the interpretation of these results.

\begin{figure*}[t]
\centering
\includegraphics[width=.76\linewidth]{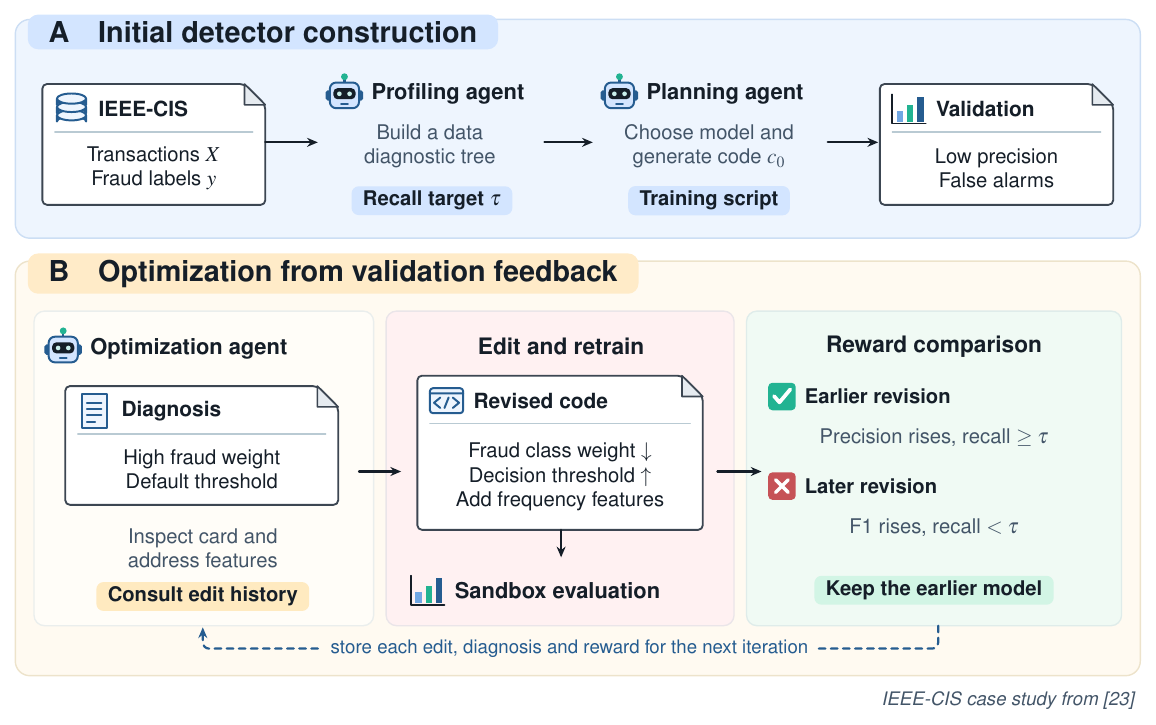}
\caption{\textbf{Detector optimization in SAGE~\cite{ref23}.} Validation feedback guides changes to the training code. In this case, the recall penalty outweighs the increase in F1 from a later revision.}
\label{fig:agent-3-1-4}
\Description{The optimization agent changes class weights, thresholds, and features. It retains the earlier model because the later increase in F1 comes at the cost of missing the recall target.}
\end{figure*}

\subsubsection{Offline Optimization of Fraud Detectors}\label{sec:3-1-4}

Optimizing fraud detectors requires reducing false alarms while maintaining sufficient recall. Alongside incremental model updates~\cite{ref20}, automated machine learning (AutoML) systems such as FLAML~\cite{ref21} and AutoGluon~\cite{ref22} use validation feedback to select configurations or combine models. If a useful feature transformation falls outside the configured search space, however, evaluating more candidates within that space cannot reveal its value.

An optimization agent uses reflection to relate a shortfall in validation performance to specific choices in the training code. Its memory links earlier diagnoses and edits to their outcomes. Drawing on this history, the agent proposes a revision, implements it in code and reruns the training program to test its hypothesis.

In SAGE’s IEEE-CIS case study~\cite{ref23} (Figure~\ref{fig:agent-3-1-4}), the Optimization Agent attributed low precision to the combination of a high fraud class weight and the default decision threshold. It also identified underused card and address fields. Alongside changes to the model parameters, the agent lowered the class weight, raised the threshold and added features encoding how often each card and address identifier appeared. Retraining improved precision while preserving the required recall. A later revision raised F1 but pushed recall below the target, so the reward function favored the earlier version.

Over five runs on IEEE-CIS, SAGE achieved a mean F1 of 0.7816, compared with 0.7291 for FLAML and 0.6134 for AutoGluon~\cite{ref23}. The experiment measures the combined effect of the code revisions. It leaves open how much each change contributed.

\subsection{Application and Identity Fraud}\label{sec:application-and-identity-fraud}

Financial institutions establish an applicant’s identity before opening an account or extending credit. Stolen credentials may pass consistency checks even when the applicant is an impostor. Remote verification adds two further risks. An applicant may present a replayed face or submit an altered identity document. The evidence ranges from simulated loan interviews to biometric and document benchmarks. Each tests a different part of the identity claim.

\subsubsection{Identity Verification in Loan Interviews}\label{sec:3-2-1}

Loan interviews supplement application screening~\cite{ref24,ref25} by testing applicants’ knowledge of their personal history. The challenge is to elicit independent evidence across successive questions. The hierarchical rule-based protocol~\cite{ref26} samples questions at random for each claim and flags the claim if incorrect replies outnumber correct ones. This tally can overstate the evidence when knowing one answer makes another predictable.

The Full-S dialogue agent~\cite{ref26} represents these dependencies in a knowledge graph. Once a high-level policy selects a claim, a second policy chooses a question about a related fact. Each reply updates neighboring nodes through message passing, allowing the second policy to reassess which facts remain informative. Because each question incurs a training penalty, the policy also learns when to stop.

\begin{figure*}[t]
\centering
\includegraphics[width=.76\linewidth]{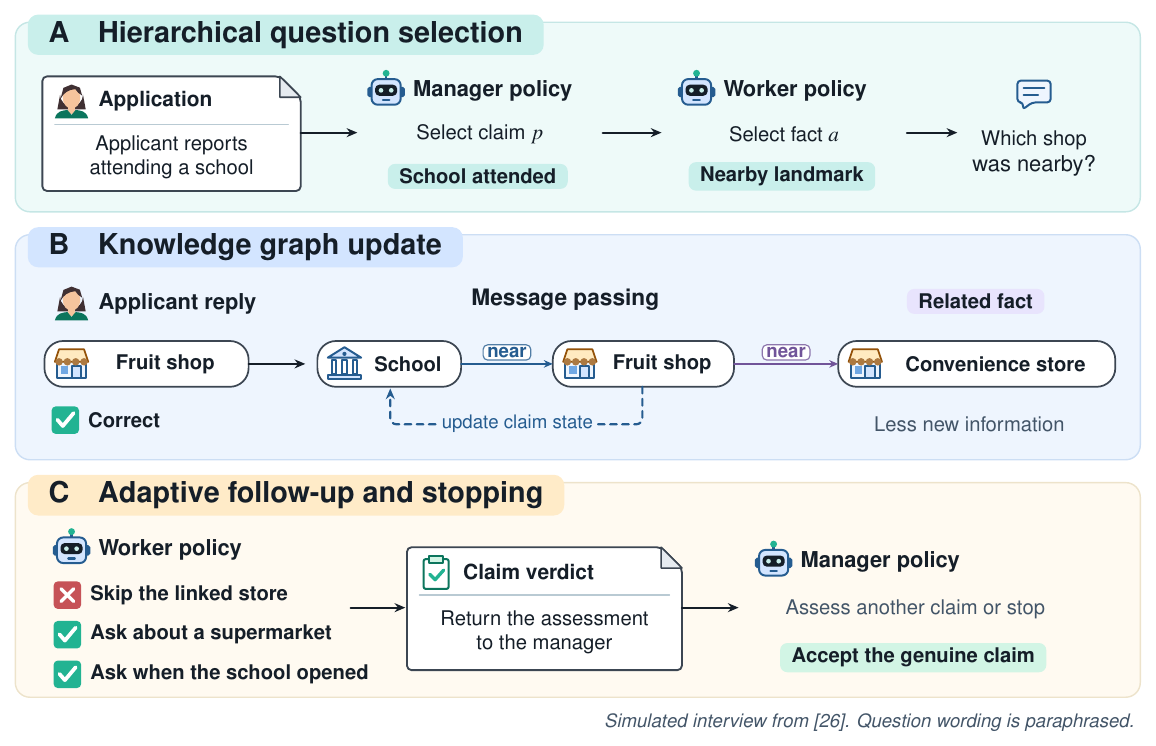}
\caption{\textbf{Identity verification in Full-S~\cite{ref26}.} An answer updates related facts in the knowledge graph. The worker skips a redundant question and gathers other evidence before the manager decides.}
\label{fig:agent-3-2-1}
\Description{The interview agent uses a knowledge graph to skip a question about a nearby store, asks about a supermarket and the school founding year, and accepts the claim.}
\end{figure*}

In the simulated interview shown in Figure~\ref{fig:agent-3-2-1}, the applicant correctly identified a fruit shop near the school in question. The graph linked the shop to a nearby convenience store, making a question about the store less informative. Full-S instead asked about a supermarket and the school’s founding year, ultimately accepting a genuine claim that the policy without message passing rejected.

In simulation, Full-S correctly classified 88.4\% of cases, compared with 78.7\% for the hierarchical rule and 80.4\% for the policy without message passing~\cite{ref26}. Full-S took 9.8 turns on average, compared with 10.4 and 7.9, respectively. The accuracy gain over the latter policy came with longer interviews.

\subsubsection{Face Presentation Attack Detection}\label{sec:3-2-2}

Remote identity verification requires distinguishing a live face from a printed photograph or video replay. Face anti-spoofing models analyze texture, depth or pulse cues~\cite{ref27,ref28}. When only a few image regions can be examined, the MAX-SCORES baseline~\cite{ref29} selects the patches with the highest classifier confidence. Independent scoring can select several patches showing the same texture because it ignores what earlier selections have already revealed.

A visual attention agent learns to choose the next region from a recurrent state that records where it has looked and what it has seen. The training reward depends on the probability assigned to the correct class after the final observation. This gives the agent an incentive to select patches that are informative together.

In DRL-FAS~\cite{ref29}, a gated recurrent unit encodes each patch’s appearance and coordinates. This memory guided the agent from the face toward the edge of a printed photograph in one example. On CASIA, with all methods inspecting eight equally sized patches, DRL-FAS achieved an equal error rate of 0.17\%, compared with 0.25\% for independent ranking and 0.32\% for random sampling.

The three methods tied on IDIAP~\cite{ref29}. The advantage of choosing patches sequentially thus varied across datasets even at the same observation budget.

\subsubsection{Detection of Altered Document Images}\label{sec:3-2-3}

Document forgery detection aims to identify and locate altered entries in financial records~\cite{ref30,ref31}. Conventional visual detectors examine edges and textures for traces of editing, while consistency checks compare related fields~\cite{ref32}. A change to a bank statement can escape visual detection if it preserves the surrounding texture, even when the amount contradicts the balance. An internally consistent edit can likewise pass a field check despite visible signs of manipulation.

Forensic agents select a detector according to the traces an edit leaves behind. Once UniShield’s Task Router~\cite{ref32} identifies a document, its Tool Scheduler assesses the available cues. It directs the Detection Agent to use DMDL-R1 for conflicting entries or AscFormer for visual irregularities.

This selection gives greater weight to the detector best suited to the available evidence. On the RTM document benchmark, UniShield achieved higher image-level F1 than either fixed detector or a majority vote.

TamperLens~\cite{ref33} applies a related principle to localization. Its region proposer identifies areas for noise and frequency analysis. The vision-language model uses these measurements to mark and explain suspected edits on FantasyID. Together, the studies show how agents direct forensic analysis to the relevant signal and image region.

\subsection{Payment Scams}\label{sec:payment-scams}

Authorized push payment scams exploit a gap between the instruction the bank receives and the explanation the customer has been given~\cite{ref34}. Confirmation of Payee checks name consistency~\cite{ref35}, and banks combine payment monitoring with warnings and staff intervention~\cite{ref36}. Nationwide also reports using a transaction-level ensemble~\cite{ref37}. These controls establish the banking context. The research below evaluates distinct decisions in scam conversations, customer interventions and incident reporting.

\begin{figure*}[t]
\centering
\includegraphics[width=.76\linewidth]{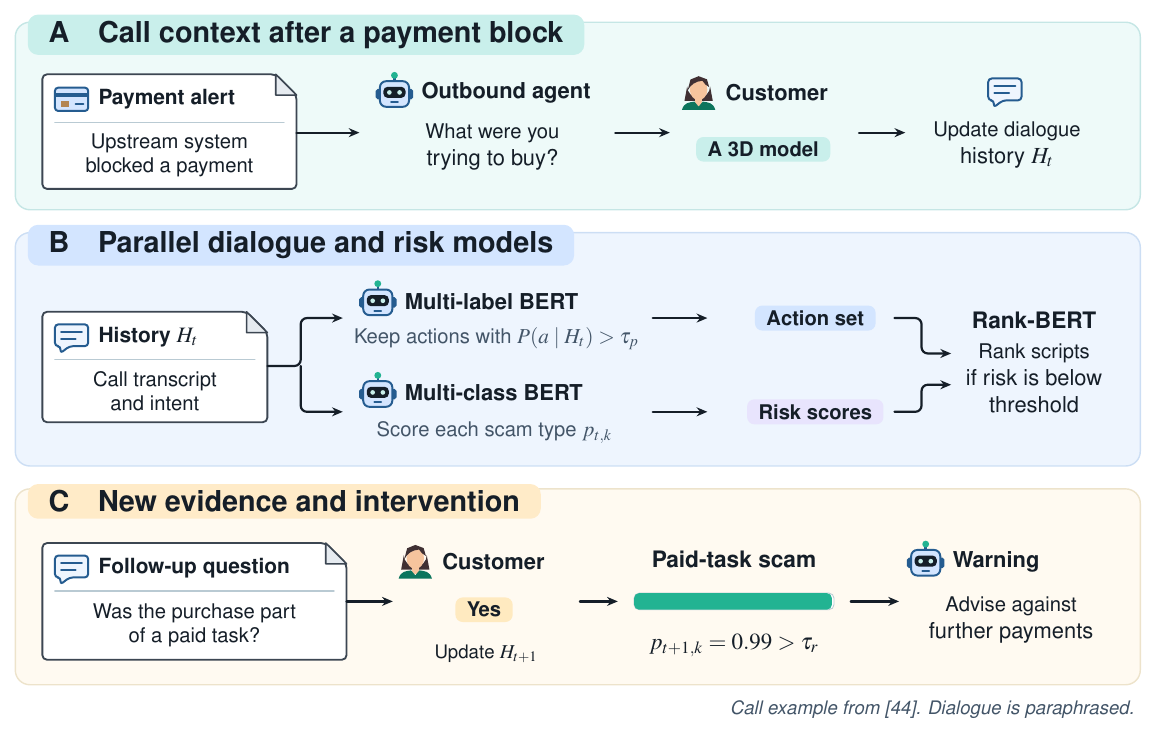}
\caption{\textbf{Payment scam intervention in IFDDS~\cite{ref44}.} Two models select dialogue actions and estimate scam risk. A reply confirming a paid task raises the estimated risk above the warning threshold.}
\label{fig:agent-3-3-2}
\Description{A dialogue model selects a question about the payment. A risk model uses the answer to decide whether to issue a warning.}
\end{figure*}

\subsubsection{Scam Detection Across Conversations}\label{sec:3-3-1}

In payment scams, a request for funds may arrive long after the exchange that earned the customer’s trust. Extending call-level detection~\cite{ref38,ref39} to ongoing conversations introduces a timing problem. Periodic checks can delay a warning, and short message windows can omit the original claim.

Monitoring agents maintain a record of earlier claims and use it to decide when to reassess a conversation. Once a payment request appears, retrieving exchanges involving the same people helps the assessor interpret the request in light of how the relationship began.

Adnan et~al.~\cite{ref40} compare a contact’s claimed identity with what the agent infers from the conversation. As suspicion rises, the system shortens the interval between checks. On ConScamBench-278, it detected 126 of 128 scams, compared with 124 under a fixed schedule. Among detected scams, the mean detection turn fell from 6.42 to 5.17. False alerts rose from three to four in 150 benign conversations.

ORACLE~\cite{ref41} illustrates why the history available at that point matters. Its Context Manager retrieves earlier exchanges involving people identified on screen. In one example, this linked repeated transfers to a job group, an app download and subsequent task instructions. Adding this memory improved detection and brought warnings forward on reconstructed sequences. Timely recognition requires both detecting a rise in risk and recovering the context that explains it.

\subsubsection{Customer Dialogue and Payment Intervention}\label{sec:3-3-2}

Dialogue-based payment intervention uses customer responses to assess scam risk and tailor the timing and content of warnings. On-screen warnings prompt customers to reconsider a transfer~\cite{ref42,ref43} but elicit little information about its purpose. Scripted calls ask about that purpose, but predefined dialogue branches restrict which questions can follow each reply~\cite{ref44}. The system may therefore identify the product without establishing whether a promised rebate induced the purchase.

Dialogue agents use the customer’s replies to decide both what to ask and when to intervene. In IFDDS~\cite{ref44}, one model selects candidate dialogue actions from the call history while another estimates the probability of each scam type. If the risk exceeds the warning threshold, the agent gives advice specific to the scheme. Otherwise, Rank-BERT ranks the candidate scripts.

In the IFDDS call shown in Figure~\ref{fig:agent-3-3-2}, the customer initially described buying a three-dimensional model. When the agent asked about paid tasks, the customer confirmed that motive, triggering advice to stop further payments.

Shing~\cite{ref45} used empathetic responses to sustain such conversations and prompted more customers to stop risky payments than a rule-based system.

Starling~\cite{ref46} similarly asks how a customer met a partner requesting airfare. Monzo~\cite{ref47} checks the customer’s explanation against supporting documents and incorporates the findings into its risk estimate. Eliciting the payment motive can thus guide both the warning and the decision to seek human review.

\subsubsection{Scam Reporting and Evidence Extraction}\label{sec:3-3-3}

Scam reporting reconstructs how initial contact led to a payment. Conventional reporting channels collect forwarded messages~\cite{ref48} and written accounts~\cite{ref49}, from which tools extract phone numbers and links~\cite{ref50}. Because static forms cannot tailor follow-up questions to the initial report~\cite{ref51}, the text available for extraction may identify the contact channel yet omit the offer that prompted payment.

Conversational agents use the facts still missing from a report to guide further questioning. Google Pay’s CASE~\cite{ref51} specifies what the interview should establish, including where contact began and how the scammer gained the customer’s trust. Its Conversational Agent uses these objectives and the preceding replies to formulate the next question.

After the interview, the Information Extractor uses annotated examples to map replies to standardized fields. For recruitment scams, the schema distinguishes the fake job offer from the platform where contact began, allowing the latter to remain unspecified.

On nearly 3,000 Google Pay India transcripts, CASE agreed with human reviewers on victim status in 83.8\% of cases and on scam type in 75.1\%~\cite{ref51}. This comparison tests how consistently the system codes the replies it receives. It leaves open whether an interview elicits more complete accounts than a static form.

\begin{figure*}[t]
\centering
\includegraphics[width=.76\linewidth]{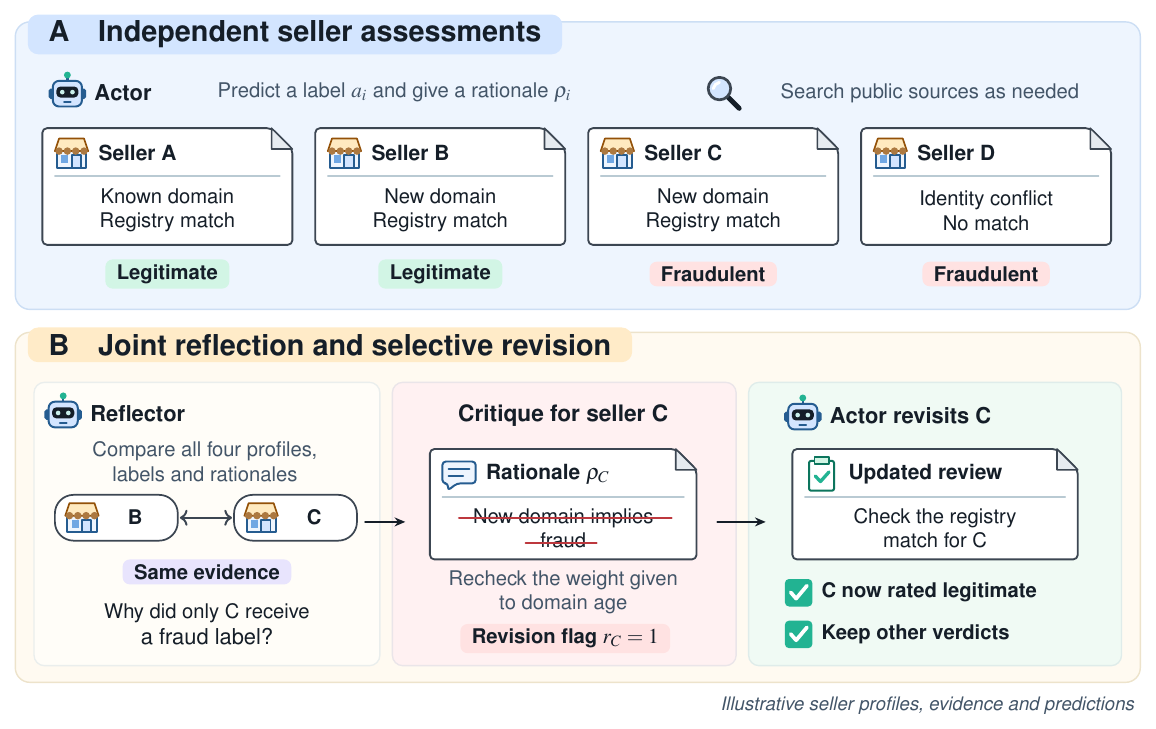}
\caption{\textbf{Joint seller review in Batch-of-Thought~\cite{ref66}.} The Reflector checks whether similar evidence led to different verdicts. Its critique directs the Actor to revisit seller C alone.}
\label{fig:agent-3-4-3}
\Description{The actor reviews multiple sellers. The reflector compares their evidence and asks the actor to reconsider seller C.}
\end{figure*}

\subsection{Merchant and Seller Fraud}\label{sec:merchant-and-seller-fraud}

Acquirers assess the legal entity behind a merchant account and monitor payment activity after approval~\cite{ref52}. Marketplaces observe a different part of the business through storefronts, seller profiles and listings. Graph models and transaction representations identify unusual processing activity~\cite{ref53,ref54}. The agent studies reviewed here examine ownership evidence, deceptive websites and individual sellers, each with a different unit of assessment.

\subsubsection{Ownership Corroboration in Merchant Onboarding}\label{sec:3-4-1}

During merchant onboarding, payment providers verify who ultimately owns or controls the business. Conventional checks compare the declared beneficial owners with those listed in corporate records~\cite{ref58}. Under strict document matching, discrepancies trigger manual review because the decision rule disregards independent evidence linking the declared owners to the business.

To resolve such discrepancies, onboarding agents look for independent evidence of each person’s role. Corporate graphs represent documented affiliations~\cite{ref55,ref56}, and entity matching links records for the same firm~\cite{ref57}. These records provide a basis for checking additional evidence retrieved from public sources.

In Gandalf~\cite{ref58}, the Related Persons Agent retrieves public evidence linking representatives and shareholders to the merchant. When the Document Reviewer flags a discrepancy, the orchestrator combines these findings with registry and internal records. A deterministic rule waives referral only if the documents are the sole concern and the evidence corroborates a representative’s or beneficial owner’s affiliation.

In a retrospective evaluation, Gandalf waived 64 of 238 review requests~\cite{ref58}. In 48 of the 64, the evidence linked only a representative to the firm. Such a link can establish an affiliation while leaving the ownership stake unresolved. Without independent review of the waived cases, the study cannot estimate how many frauds the policy would miss.

\subsubsection{Deceptive Storefront Detection}\label{sec:3-4-2}

LOKI finds search queries likely to lead to fraudulent sites~\cite{ref59}. Screening models assess domain and page features~\cite{ref60} or classify a site from its content and explain the verdict~\cite{ref61}. In ScamFerret’s single-turn baseline~\cite{ref63}, the evidence is fixed before analysis begins. The model can read the URL and homepage, but it cannot follow a link to the terms of sale and use the company name disclosed there to check external sources.

While TrustNet’s specialist agents examine the seller’s language for pressure tactics~\cite{ref62}, browsing agents use links in the same text to investigate the seller’s identity. ScamFerret~\cite{ref63} follows a policy link, extracts the operator’s name and uses it to search for independent reports.

ScamFerret’s tool logs show that its GPT-4 agent visited company and policy pages and searched for business names or domain reviews. On shopping sites, adding tools improved F1 over the same model given only the URL and homepage. The Gemini agent relied more heavily on reading the sites themselves and scored below Beyond Phish~\cite{ref60} on English shopping sites.

The value of browsing depends on how the agent uses each new lead to test a retailer’s claims against independent evidence.

\begin{figure*}[t]
\centering
\includegraphics[width=.76\linewidth]{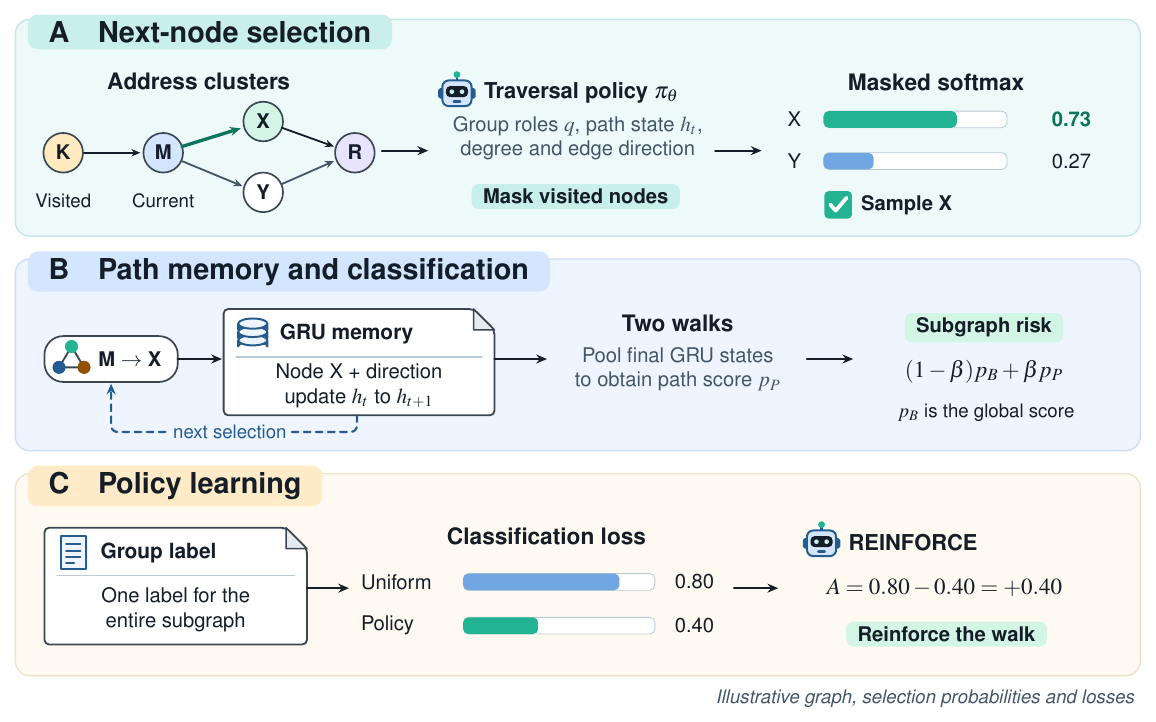}
\caption{\textbf{Suspicious subgraph classification by learned traversal~\cite{ref75}.} The agent chooses which neighbors to inspect. A lower classification loss than uniform sampling reinforces the selected walk.}
\label{fig:agent-3-5-1}
\Description{A traversal agent chooses neighbors in a transaction graph. The classifier compares losses from the resulting subgraph and a uniformly sampled subgraph.}
\end{figure*}

\subsubsection{Marketplace Seller Fraud Detection}\label{sec:3-4-3}

Marketplace fraud detection requires consistent judgments about individual sellers. Conventional models learn from listing attributes~\cite{ref64} or patterns in transaction amounts, times and locations~\cite{ref65}. At review time, the individual reflection baseline in Batch-of-Thought~\cite{ref66} examines only the current seller’s profile, verdict and rationale. Without access to comparable decisions, the reviewer cannot tell whether the model consistently weighed a cue such as an unfamiliar email domain across sellers.

Cross-case reflection makes these judgments available for comparison. The reviewing agent examines several profiles alongside their predicted labels and rationales, identifies decisions that warrant reconsideration and specifies which inferences to revisit.

In Batch-of-Thought~\cite{ref66}, the Actor initially evaluates each seller independently and can search for unfamiliar companies. The Reflector then reviews four assessments together, critiques each decision and flags those requiring revision. The Actor revisits only the flagged profiles using that feedback. In the example in Figure~\ref{fig:agent-3-4-3}, only seller C receives a second review. With GPT-4o, joint reflection raised seller classification accuracy from 69.3\% under individual reflection to 74.0\%.

Here, sellers serve as a reference for assessing the consistency of individual judgments. Establishing common control across storefronts requires separate evidence, such as the shared merchant identifiers collected by ScamMagnifier~\cite{ref67}.

\subsection{Illicit Fund Flows}\label{sec:illicit-fund-flows}

Investigations of fraud proceeds often begin with an alert on a receiving account~\cite{ref68}. Banks use account histories and relationships to rank suspected money mules~\cite{ref69,ref70}. The next task is to distinguish related transfers from ordinary activity through intermediaries. A documented cross-border case illustrates how fragmented the record becomes~\cite{ref71}. The studies below evaluate transaction groups, paths and supporting records. These outcomes leave the membership of a criminal organization unresolved.

\subsubsection{Suspicious Subgraph Classification}\label{sec:3-5-1}

In the Elliptic dataset, the unit of classification is a Bitcoin transaction~\cite{ref72}. In Elliptic2, the label applies to a subgraph~\cite{ref73}. A group of transfers can connect a known illicit source to a legitimate service even when individual transfers appear routine. The Deep Sets variant of RevClassify~\cite{ref74} summarizes senders and recipients separately, while a random walk~\cite{ref75} samples links within the group. Summarizing only the endpoints conceals which intermediaries connect them. Random sampling can also miss those routes because it gives every eligible neighbor the same chance of selection, regardless of earlier findings.

To prioritize informative links, Buu and Kim~\cite{ref75} train a traversal agent that records visited address clusters and transfer directions in recurrent memory. At each step, the agent uses this history and the roles of neighboring clusters to decide which cluster to visit next.

During training, a lower classification loss than uniform sampling on the same subgraph gives the selected walk a positive advantage (Figure~\ref{fig:agent-3-5-1}). The group label thus teaches the agent which connections aid classification, even without labels for individual links.

In one case~\cite{ref75}, the selected links revealed how several funders reached a common recipient through intermediaries. Adding this evidence to the global score brought a previously missed group above the detection threshold. Relative to random sampling, learned traversal substantially improved average precision for the path classifier, with a smaller gain for the combined detector.

\begin{figure*}[t]
\centering
\includegraphics[width=.76\linewidth]{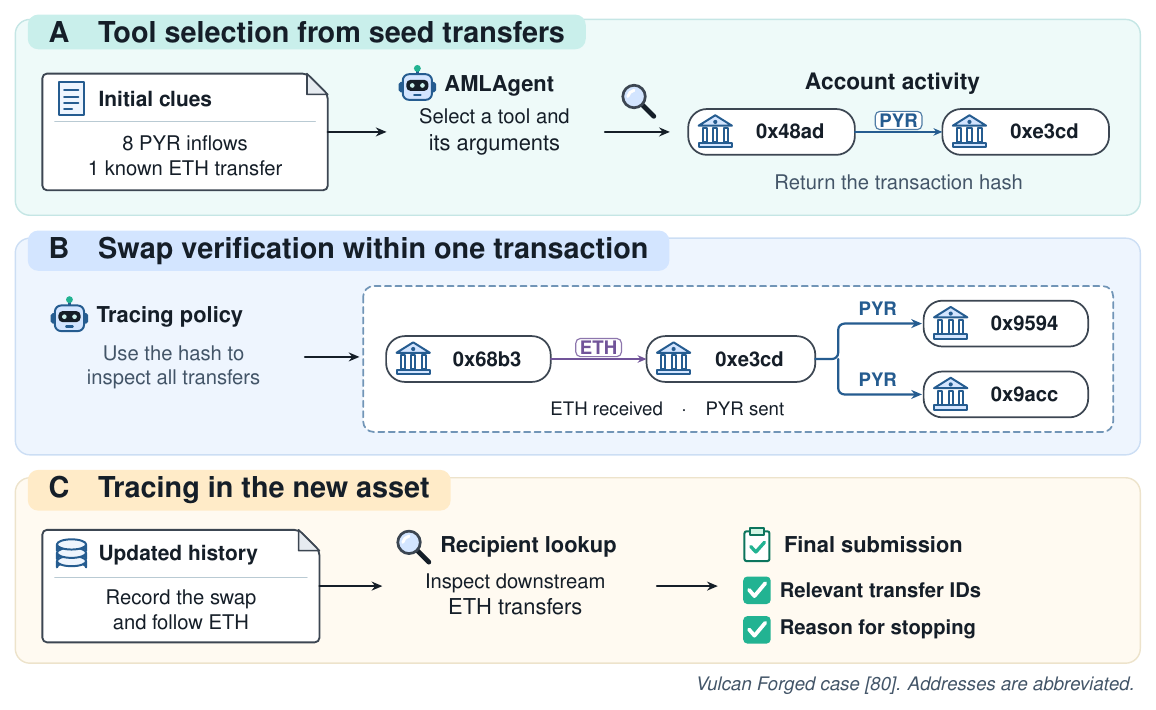}
\caption{\textbf{Cross-asset tracing in AMLAgent~\cite{ref80}.} A single transaction ties outgoing PYR to incoming ETH. The agent uses that evidence to trace subsequent ETH transfers from the same account.}
\label{fig:agent-3-5-2}
\Description{An exchange transaction links an outgoing token to an incoming asset, allowing the agent to continue tracing funds in ETH.}
\end{figure*}

\subsubsection{Tracing Transfers Across Multiple Accounts}\label{sec:3-5-2}

Tracing fraud proceeds requires attributing outgoing transfers to a specific deposit. Graph methods identify suspicious flows through intermediaries from transaction amounts and timing~\cite{ref76,ref77,ref78}, even across institutions~\cite{ref79}. For individual transfers, the first-in, first-out (FIFO) baseline in CryptoFlowBench~\cite{ref82} allocates each outflow to the oldest unspent deposits of the same asset. A swap breaks this chain because the proceeds enter the account in a different asset, which FIFO tracks separately.

Tracing agents connect the two asset histories by inspecting the transfers within a single exchange transaction. Once the agent establishes which asset the intermediary received in return, it queries that account’s subsequent outflows in the new asset to identify the next recipients.

In the Vulcan Forged case (Figure~\ref{fig:agent-3-5-2}), AMLAgent~\cite{ref80} located a PYR token transfer in an account history. Inspecting the underlying transaction revealed that the intermediary sent PYR and received ether. Following the ether recipients then linked a known downstream transfer to the original PYR.

When funds split, RiskTagger~\cite{ref81} checks tentative risk assessments against earlier findings and prioritizes recipients accounting for most of the outgoing value.

ChainSleuth~\cite{ref82} scores each link and follows those above a probability threshold. Across 51 tracing tasks, path F1 was 0.340 for FIFO, 0.734 for ChainSleuth with Qwen3.6-27B and 0.202 with DeepSeek-V4-Flash. The authors also observed failures to follow the tool protocol. The comparison therefore captures both the choice of paths and the ability to execute the search.

\begin{figure*}[t]
\centering
\includegraphics[width=.76\linewidth]{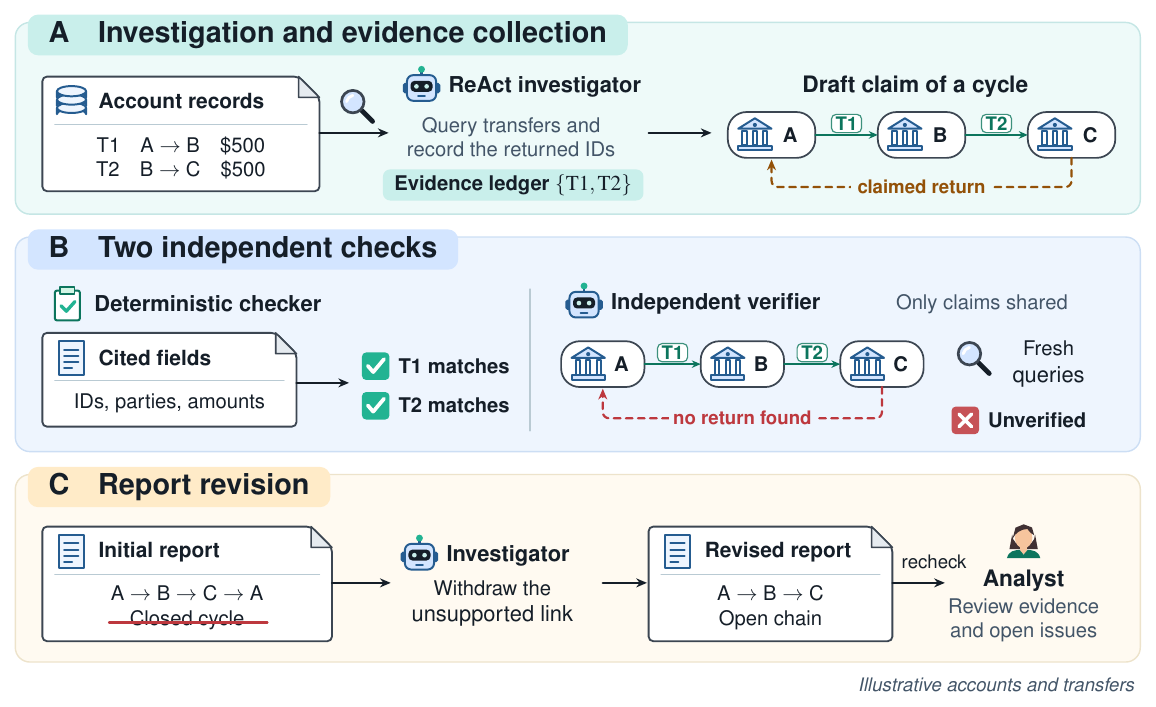}
\caption{\textbf{Transaction evidence verification in ELMI~\cite{ref83}.} The cited transfers pass the field check. A separate agent cannot verify a return from C to A, so the investigator withdraws the cycle claim.}
\label{fig:agent-3-5-3}
\Description{The investigator proposes a cycle. A verifier checks individual transfers and finds no evidence that funds return to the starting account.}
\end{figure*}

\subsubsection{Verification of Transaction Evidence}\label{sec:3-5-3}

Verifying a reported flow of funds requires testing whether the cited transactions support the claimed pattern. The conventional field check~\cite{ref83} retrieves each transaction by identifier and compares its sender, recipient, amount, currency and timestamp with the report. An open chain of transfers can pass every check even when the report describes a cycle. Establishing a cycle requires a further test across records to confirm that funds returned to the starting account.

In ELMI~\cite{ref83}, the investigator can cite only transactions retrieved into an evidence ledger. An independent verifier receives the resulting claims without the investigator’s reasoning. To assess the proposed pattern, it reconstructs the links from fresh queries about the accounts and their counterparties. Its review identifies which links lack support, directing the investigator to revise the interpretation or withdraw the claim. In Figure~\ref{fig:agent-3-5-3}, the verifier confirms both cited transfers but finds no record of a return to the source.

Fu~\cite{ref83} tested the verifier on synthetic banking records from AMLworld~\cite{ref84}. When the reported laundering pattern changed but the cited transactions stayed the same, the verifier caught 71\% of the substitutions. Every altered report passed the field check.

Verification also guides further inquiry. In LOCARD~\cite{ref85}, the Critic checks transfer timing and economic plausibility, prompting the Orchestrator to revisit questionable links. On 31 tasks drawn from a single theft, the ABF-Bench agent achieved higher edge precision than breadth-first search (0.92 versus 0.78) and lower recall (0.75 versus 0.88)~\cite{ref86}. Some additional transfers found by the broader search fell outside the scope of the reference investigation.

The two checks answer different questions. A verifier can establish that a reported path closes a cycle~\cite{ref83}. Its verdict tells the investigator little about the transfers missed when a search ended early~\cite{ref86}.

\subsection{Comparisons Across Domains}\label{sec:3-6}

The same choice recurs in a loan interview, a storefront review and a transfer investigation. Once an agent has a plausible explanation, should it seek another piece of evidence? In the interview, a second question about a nearby landmark may add little because the two answers are closely related~\cite{ref26}. On the storefront, a company name in the terms of sale makes a search for independent reports possible~\cite{ref63}. The first finding gives the agent a reason to skip a question. The second gives it a reason to continue.

Feedback also serves different purposes across cases. The seller reviews in Batch-of-Thought~\cite{ref66} give the agent examples against which to check its own reasoning. Several sellers can receive consistent judgments even if the same inference is wrong in every case. SR-Fraud~\cite{ref10} can check a proposed rule against outcomes that arrived after the original decisions. The latter comparison depends on which payments went through and which customers subsequently reported fraud.

These differences determine what an experiment can establish. A comparison at a fixed number of queries tests how well the agent chooses evidence. Holding the fraud miss rate constant lets researchers compare how much review each method requires. The next section examines the labels needed to make either comparison credible.

\begin{table*}[t]
  \centering
  \caption{What a positive label establishes in each domain.}\label{tab:labels}
  \small
  \setlength{\tabcolsep}{3.5pt}
  \begin{tabularx}{\linewidth}{@{}L{.17\linewidth}L{.39\linewidth}Y@{}}
    \toprule
    \textbf{Decision and unit} &
    \textbf{How the study obtains a label} &
    \textbf{What the comparison measures} \\
    \midrule
    Screen a payment &
    The bank uses an analyst’s verdict or a later cardholder report~\cite{ref1}. &
    Fraud detected among payments with observed outcomes. The two sources have different delays. \\
    \addlinespace[2.3pt]
    Verify an applicant &
    An interview simulator assigns identity status and specifies which claims an impostor falsifies~\cite{ref26}. &
    Correct decisions and questions used under the simulator’s assumptions. \\
    \addlinespace[2.3pt]
    Code a scam report &
    Human reviewers classify victim status and scam type from the interview transcript~\cite{ref51}. &
    Agreement on the account given by the customer. Missing facts remain unobserved. \\
    \addlinespace[2.3pt]
    Assess a seller &
    Experts review a shop and a product listing for deception or a policy violation~\cite{ref66}. &
    Agreement with the review criteria. A policy violation alone need not imply financial loss. \\
    \addlinespace[2.3pt]
    Trace a transfer &
    Investigators link transfers to a known incident using reports and attributed addresses~\cite{ref80}. &
    Recovery of documented transfers within the scope of that investigation. \\
    \bottomrule
  \end{tabularx}
\end{table*}

\section{Evaluation}\label{sec:evaluation}

Evaluating AI agents in financial fraud detection requires assessing the accuracy of their decisions, the effectiveness of their actions, and the resources required to achieve a given outcome. The appropriate evaluation criteria vary across fraud domains. Transaction screening emphasizes the identification of fraudulent payments, while scam prevention requires timely intervention and financial investigations depend on the completeness and reliability of retrieved evidence. These differences determine how ground truth labels are obtained, which performance metrics are appropriate, and how agent-based approaches should be compared with existing methods.

\subsection{Ground Truth and Label Acquisition}\label{sec:4-1}

Ground truth labels provide the reference against which an agent’s predictions, decisions, and investigative findings are evaluated. Depending on the application, labels may correspond to individual transactions, applicants, conversations, merchants, or groups of financial entities. Existing studies primarily obtain labels from operational records, human annotation, controlled simulations, and documented fraud investigations (Table~\ref{tab:labels}).

Operational labels are commonly derived from confirmed fraud reports, chargebacks, customer complaints, and analyst investigations~\cite{ref1}. Human annotation is particularly relevant when evaluating unstructured information, such as customer conversations~\cite{ref51} and merchant profiles~\cite{ref66}. Controlled simulations provide an alternative when obtaining verified fraud cases is difficult. For example, simulated loan interviews assign an identity status to each applicant and specify which personal information an impostor misrepresents~\cite{ref26}. In financial investigations, documented incidents and attributed blockchain addresses provide reference transactions for evaluating fund tracing~\cite{ref80}.

Two characteristics of financial fraud complicate label acquisition. First, fraud labels are often delayed. A transaction initially classified as legitimate may subsequently be disputed by the customer~\cite{ref1}. Second, the availability of labels depends on previous screening and investigation policies. Suspicious transactions are more likely to receive manual review, while declined transactions may never produce observable financial outcomes. This introduces the selective labels problem~\cite{ref92}.

Reliable evaluation therefore requires distinguishing confirmed legitimate cases from unresolved cases, recording when labels become available, and specifying the observation period used to establish outcomes. Independent review of sampled cases outside the existing alert population can further reduce selection bias. For manually annotated datasets, reporting annotation procedures and inter-annotator agreement helps establish the reliability of the reference labels.

\subsection{Evaluation Across Fraud Domains}\label{sec:4-2}

The evaluation of each fraud domain should reflect the financial decision being supported and the consequences of incorrect actions.

\textbf{Transaction Fraud.} Transaction screening is commonly evaluated using precision, recall, F1-score, and the area under the precision--recall curve (AUPRC). Given the substantial class imbalance in financial transactions, these metrics provide useful information about the trade-off between fraud detection and false alerts. Dollar-weighted recall additionally measures the proportion of total fraudulent transaction value detected. Qu et~al.~\cite{ref6} compare the value of legitimate payments declined at equivalent levels of dollar-weighted recall. For rule generation and detector optimization, evaluation should also measure the incremental fraud coverage and false positives resulting from proposed modifications~\cite{ref10,ref23}.

\textbf{Application and Identity Fraud.} Evaluation depends on the type of identity evidence examined. Interview agents are assessed through classification accuracy and the average number of questions required to reach a decision~\cite{ref26}. Face presentation attack detection commonly uses the equal error rate (EER), at which false acceptance and false rejection rates are equal~\cite{ref29}. Document fraud detection incorporates image-level classification and localization metrics, including F1-score and intersection over union (IoU), to assess whether altered regions are correctly identified~\cite{ref31,ref33}. Comparisons should account for the number of questions, image regions, or verification procedures available to each method.

\textbf{Payment Scams.} Scam detection requires evaluating both predictive accuracy and intervention timeliness. Relevant metrics include precision, recall, false positive rate, and the number of conversational turns preceding detection. Adnan et~al.~\cite{ref40} report that adaptive monitoring detected 126 of 128 scam conversations, compared with 124 under a fixed monitoring schedule. The average detection time decreased from 6.42 to 5.17 conversational turns, while false alerts increased from three to four among 150 legitimate conversations. For customer intervention, additional outcomes include payment cancellation, customer response, and subsequent financial losses~\cite{ref44,ref45}. Scam reporting agents can be evaluated through agreement with human annotations on victim status, scam categories, and extracted information~\cite{ref51}.

\textbf{Merchant and Seller Fraud.} Merchant assessment commonly involves classification accuracy, precision, recall, and F1-score at the website or seller level~\cite{ref63,ref66}. Merchant onboarding additionally requires evaluating manual referral rates and the accuracy of verified business relationships. Gandalf~\cite{ref58}, for example, reduced manual review requirements by corroborating business affiliations. Establishing the safety of these reductions requires independent verification of waived cases to determine whether fraudulent applications were overlooked.

\textbf{Illicit Fund Flows.} Evaluation varies according to whether the objective is suspicious subgraph classification, transaction tracing, or evidence verification. Subgraph classification commonly uses average precision to assess the ranking of suspicious transaction groups~\cite{ref75}. Fund tracing measures the precision and recall of recovered transactions and paths~\cite{ref80,ref81,ref82}. Evidence verification further examines whether cited transactions support the reported relationships and laundering patterns~\cite{ref83}. In AMLBench~\cite{ref80}, agents retrieved an average of 84.73\% of the reference transactions across 24 incidents but included only 59.74\% in their final reports. This distinction allows researchers to identify whether errors arise during evidence retrieval or subsequent analysis.

\begin{table*}[t]
  \centering
  \caption{Representative fraud datasets, their labels, and the decisions they support.}\label{tab:datasets}
  \small
  \setlength{\tabcolsep}{3.5pt}
  \begin{tabularx}{\linewidth}{@{}L{.205\linewidth}L{.31\linewidth}Y@{}}
    \toprule
    \textbf{Dataset or benchmark} &
    \textbf{Records and scope} &
    \textbf{Label and suitable use} \\
    \midrule
    European Credit Card~\cite{ref94} &
    284,807 card transactions over two days, including 492 frauds. &
    The transaction label supports rare-event ranking. Two days provide limited evidence about changing fraud patterns. \\
    \addlinespace[3.4pt]
    IEEE-CIS~\cite{ref23,ref95} &
    590,540 labeled online payments with transaction and identity fields. &
    Vesta labels chargebacks and directly linked payments as fraud. It assigns a negative label after 120 days without such evidence. \\
    \addlinespace[3.4pt]
    Sparkov and IBM CCTD~\cite{ref17} &
    Synthetic card histories with transaction-level labels. &
    Simulation supplies the fraud status. Investigators can revisit purchases near the detector’s threshold. \\
    \addlinespace[3.4pt]
    PaySim~\cite{ref19,ref96} &
    6,362,620 simulated mobile money transactions. &
    Separate fields record simulated fraud and the screening rule’s decision. \\
    \addlinespace[3.4pt]
    Bank Account Fraud (BAF)~\cite{ref24} &
    Six synthetic datasets of one million applications each. &
    Fraudulent account opening is labeled at the application level. The variants support studies of changes in applicant populations. \\
    \addlinespace[3.4pt]
    AIForge-Doc~\cite{ref31} &
    4,061 document images with edited fields. &
    A mask identifies the reinserted field and supports forgery localization. \\
    \addlinespace[3.4pt]
    ConScamBench-278~\cite{ref40} &
    128 scam conversations, including 18 simulated cases, and 150 legitimate conversations. &
    Human annotations support the analysis of scam detection and warning timeliness. \\
    \addlinespace[3.4pt]
    ScamFerret~\cite{ref63} and FraudDet~\cite{ref66} &
    2,400 websites and 1,793 seller profiles, respectively. &
    Reviewers classify websites and individual sellers. Seller classification criteria also include policy violations. \\
    \addlinespace[3.4pt]
    Elliptic2~\cite{ref73} &
    121,810 labeled Bitcoin subgraphs, including 2,763 suspicious subgraphs. &
    Endpoint attribution defines suspicious paths. Labels apply to groups of transfers. \\
    \addlinespace[3.4pt]
    AMLBench~\cite{ref80} &
    24 documented incidents across 5.05 million Ethereum transfers. &
    Incident records identify relevant transfers, while query logs capture the evidence retrieved during investigation. \\
    \bottomrule
  \end{tabularx}
\end{table*}

\subsection{Comparative Evaluation and Experimental Design}\label{sec:4-3}

Comparing AI agents requires consistent experimental conditions, appropriate baselines, and clearly defined evaluation populations. Relevant baselines include conventional rule-based systems, supervised learning models, fixed investigation procedures, and LLMs operating without agent capabilities. Ablation studies can further isolate the contributions of memory, planning, tool use, and reflection.

The selection of evaluation cases is particularly important. Shuster et~al.~\cite{ref17} assigned 1,500 transactions closest to a detector’s decision threshold to an investigation agent and observed improvements in overall F1-score across two synthetic datasets. Sharma~\cite{ref19} evaluated an investigation agent on 60 selected PaySim transactions. The agent corrected two classification errors while introducing six additional errors, reducing accuracy from 71.7\% to 65.0\%. These studies evaluate different populations and outcomes. Reporting performance on both the investigated subset and the complete transaction population would facilitate more meaningful comparisons.

Data partitioning also affects the interpretation of reported results. Chronological splits assess generalization to future fraud patterns, while entity-disjoint splits evaluate performance on previously unseen customers, merchants, or accounts. For adaptive agents, training and rule revision should use only information available at the time of each decision~\cite{ref10,ref23}. Comparisons should additionally control for computational resources, tool access, investigation budgets, and human involvement.

Finally, improvements in task-level performance should be examined alongside their financial and operational consequences. Relevant measures include fraud losses, legitimate transaction value declined, processing latency, computational expenditure, and manual review workload. Controlled comparisons between existing and agent-based intervention policies can help establish whether improvements in detection and investigation translate into measurable reductions in financial losses.

The reliability of these evaluations ultimately depends on the availability, representativeness, and labeling quality of the underlying datasets. Section~\ref{sec:benchmarks} reviews the benchmarks and data sources commonly used across the five fraud domains.

\section{Benchmarks and Data}\label{sec:benchmarks}

The evaluation criteria discussed in Section~\ref{sec:evaluation} determine the type of data required to assess AI agents. Transaction screening relies primarily on historical payment records, while identity verification, scam detection, and financial investigations require additional information from documents, conversations, business records, and transaction networks. Existing studies draw on publicly available datasets, synthetic financial environments, and proprietary operational data.

Transaction fraud detection has the most established collection of benchmarks. Baisholan et~al.~\cite{ref93} reviewed 44 credit card fraud detection studies that preserved the original class distribution. Among these studies, 32 used the European Credit Card Fraud dataset, three used IEEE-CIS, three used Sparkov, and two used PaySim. These datasets provide different combinations of transaction attributes, customer histories, and fraud scenarios. Table~\ref{tab:datasets} summarizes representative datasets and benchmarks across the five fraud domains.

Benchmarks in the remaining domains are more task-specific. Identity verification studies combine application datasets with simulated interviews~\cite{ref26} and biometric benchmarks such as CASIA-FASD and Replay-Attack~\cite{ref29}. Scam detection research extends conversational datasets to sequences of interactions across multiple applications~\cite{ref41}. Merchant fraud studies primarily use website content, seller profiles, and product listings~\cite{ref63,ref66}. Financial investigations increasingly incorporate transaction graphs and documented criminal incidents~\cite{ref73,ref80}, alongside synthetic banking environments such as AMLworld~\cite{ref84}.

Proprietary datasets provide additional information about operational decisions and historical fraud patterns. For example, SR-Fraud~\cite{ref10} uses 16,140 previously approved transactions across nine weekly cycles, including 813 confirmed fraudulent transactions. The dataset retains confirmed fraud cases while subsampling legitimate transactions, resulting in a benchmark fraud rate of 5.04\%.

A remaining limitation is the availability of datasets that capture complete agent interactions. Most existing benchmarks provide historical observations and predefined labels, while comparatively few record alternative actions, intermediate evidence, investigation costs, and subsequent financial outcomes within the same environment. Developing benchmarks that incorporate these elements represents an important direction for future research.

\section{Next Steps and Future Work}\label{sec:outlook}

AI agents have demonstrated potential in transaction screening, identity verification, scam prevention, and financial investigations. However, existing research provides limited evidence on their long-term effectiveness, operational reliability, and financial impact. Based on the limitations identified in this survey, we outline four directions for future research.

\subsection{Developing Interactive Benchmarks}\label{sec:6-1}

Most existing fraud detection benchmarks provide historical observations and predefined labels. Evaluating agent behavior requires additional information about the actions available at each stage and the evidence obtained through those actions. For example, interview agents select questions based on previous responses~\cite{ref26}, while investigation agents determine which transaction records to retrieve~\cite{ref17}. Future benchmarks should support interactive decision-making, alternative investigation strategies, and comparable resource constraints. Such environments would enable researchers to assess the effectiveness and efficiency of sequential evidence acquisition.

\subsection{Adapting to Evolving Fraud Patterns}\label{sec:6-2}

Fraud patterns evolve as fraudsters adapt to existing detection mechanisms. Recent studies demonstrate how agents use historical feedback to revise detection rules~\cite{ref10} and optimize predictive models~\cite{ref23}. However, delayed fraud confirmation and selective investigation can limit the reliability of this feedback~\cite{ref1,ref92}. Future research should examine how agents adapt under incomplete and delayed supervision. Longitudinal evaluations should measure adaptation speed, detection performance, and the stability of updated strategies across different periods.

\subsection{Measuring Financial and Operational Impact}\label{sec:6-3}

Improvements in predictive accuracy and investigative efficiency do not necessarily translate into lower financial losses. For example, a customer may cancel a suspicious payment following an automated warning but subsequently complete the transaction through another channel. Future studies should evaluate agent interventions over extended observation periods and incorporate financial outcomes, including fraud losses, legitimate transaction value declined, and investigation costs. Controlled comparisons with existing operational procedures would help establish the economic benefits of deploying AI agents.

\subsection{Strengthening Evidence Reliability and Human Oversight}\label{sec:6-4}

Financial investigations require accurate, complete, and verifiable evidence. Recent approaches incorporate transaction tracing and independent verification to support investigative conclusions~\cite{ref80,ref83}. Nevertheless, agents may overlook relevant transactions or terminate investigations prematurely~\cite{ref86}. Future research should examine how agents assess evidence sufficiency, communicate uncertainty, and determine when human intervention is necessary. Maintaining traceable records of agent actions and supporting evidence would facilitate independent review and accountability.

Overall, advancing AI agents in financial fraud detection requires closer integration of agent capabilities, evaluation methodologies, and operational requirements. Establishing how agent decisions affect financial outcomes under realistic conditions remains essential to their reliable and effective deployment.


\end{document}